\documentclass[]{raa}  
\usepackage{graphicx,times}             
\usepackage{natbib}
\usepackage{amssymb,amsmath}
\bibpunct{(}{)}{;}{a}{}{,}

\usepackage{multirow}
\usepackage{color}

\usepackage{ulem}

\usepackage[pagebackref=true]{hyperref}

\begin{document}

  \title{Calibration Precision of a High-Impedance Receiver in the 21-cm Global Spectrum Experiment}

   \volnopage{Vol.0 (202x) No.0, 000--000}      
   \setcounter{page}{1}          

   \author{Cong Zhang  
      \inst{1,2}
    \and Jiacong Zhu 
      \inst{1,2}
   \and Jiaqin Xu 
      \inst{1,2}
   \and Shijie Sun 
      \inst{1}
   \and Shenzhe Xu 
      \inst{1}
   \and Jixia Li 
      \inst{1}
   \and Jiajun Yuan 
      \inst{1,3}
   \and Suonanben 
      \inst{4}
   \and Fengquan Wu 
      \inst{1,2,*}
   \and Xuelei Chen 
      \inst{1,2,*}\footnotetext{$*$Corresponding Authors.}
   }

   \institute{State Key Laboratory of Radio Astronomy and Technology, National Astronomical Observatories, CAS, A20 Datun Road, Chaoyang District, Beijing, 100101, P. R. China; {\it wufq@bao.ac.cn, xuelei@cosmology.bao.ac.cn}\\
        \and
             School of Astronomy and Space Science, University of Chinese Academy of Sciences, Beijing 100049, P. R. China\\
        \and
             School of Mechanical Engineering, Hangzhou Dianzi University, Hangzhou, 310018, P. R. China\\
        \and
             School of Physics and Astronomy, Sun Yat-Sen University, No.2 Daxue Road, Zhuhai, 519082, P. R. China\\
\vs\no
   {\small Received 202x month day; accepted 202x month day}}

\abstract{The 21-cm global spectrum provides an excellent window to observe the evolution of the early Universe. 
A high impedance receiver can be used in the global spectrum experiment, which offers a nearly uniform response over a large relative bandwidth, thus breaking the limitation imposed by the impedance matching between antenna and receiver. This paper analyzes the measurement precision of the high-impedance receiver in global spectrum experiment. We consider the main systematic errors: the vector network analyzer (VNA) measurement error, the temperature measurement error, and the gain stability error. We use Monte Carlo simulation to generate 10,000 sets of error combinations, and assess their impacts on observational results. For our experiment setup, we find that the level of systematic error is about 35 mK. This result is applicable to the  Hongmeng Project (also known as the Discovering Sky at the Longest wavelength or DSL project), which will deploy an array of satellites on the cislunar orbit by a single rocket launch, to make low frequency imaging and global spectrum measurements. One of the satellites is dedicated to the 21-cm global spectrum observation in the 30–120 MHz frequency range, which employs a multi-receiver design scheme, to minimizes systematic effects by cross-comparison of different receiving channels. The high-impedance channel is one to be used. Thus, within an acceptable range of systematic errors, the high-impedance receiver can provide a good measurement of the 21-cm signal, even if the 21-cm signal feature spans a broad frequency range.
}

   \authorrunning{Cong Zhang et al.}            
   \titlerunning{The Calibration Precision of a High-Impedance Receiver}  

   \maketitle

%
%
\section{INTRODUCTION}           
\label{sect:intro}

During the early epochs of cosmic evolution, baryonic matter was predominantly in the form of neutral hydrogen (HI), rendering the 21-cm radiation from the hyperfine transition of hydrogen a crucial probe for observational studies. The 21-cm signal from the early universe is redshifted by cosmic expansion to frequencies below 200 MHz, making it accessible to low-frequency radio telescopes~(\citealt{madau199721,furlanetto2006,Pritchard2012,Cohen2017}).

Over the past decade, a simpler approach for probing the 21-cm signal—the global spectrum experiments—has been steadily developed. Unlike large interferometric arrays that map the sky, such experiments require only a single antenna, offering substantial advantages in construction cost and data volume. The designs of experiments employ a nearly frequency-independent wide beam antenna to observe the sky, in the hope of measuring the mean redshifted 21-cm spectral feature over a large span of directions. The foregrounds such as the Galactic synchrotron emission, and the Cosmic Microwave Background (CMB) are subtracted from the sky-averaged spectrum, ultimately yielding the 21-cm global spectrum.  The 21-cm feature in this spectrum reflects astrophysical processes across different cosmic epochs, thereby providing unique insights into the early evolution of the universe~(\citealt{Chen2004,Pritchard2008,Cohen2018,Novo2023,Mondal2024}). However, to detect such features, the instrumental responses has to be carefully calibrated. 

Currently, a number of ground-based experiments is conducting, such as the Experiment to Detect the Global Epoch-of-Reionization Signature (EDGES,\citealt{bowman2018absorption}), the Shaped Antenna measurement of the background RAdio Spectrum (SARAS, \citealt{singh2018saras}), the Sonda Cosmológica de las Islas para la Detecciónde Hidrógeno Neutro  (SCI-HI, \citealt{voytek2014probing}), the Probing Radio Intensity at high-z from Marion (PRIzM, \citealt{philip2019probing}), the Large-Aperture Experiment to Detect the Dark Age (LEDA, \citealt{Price2018}) and the Radio Experiment for the Analysis of Cosmic Hydrogen (REACH, \citealt{Eloy2019,Eloy2022}). We have also deployed several set of ground-based global spectrum instruments with different designs near the site of the Tianlai experiment at Hongliuxia station~(\citealt{Li2020,Wu2020}) and the Antarctica (\citealt{Sun:2025ewy}), and have obtained some preliminary observational data~(\citealt{zhang2025precision,xu2025progress}).

However, ground-based observations face severe challenges from ionospheric distortions, radio frequency interference (RFI), and ground effect, all of which further obscure the faint 21-cm signal. To overcome these limitations, the Hongmeng Project proposes observing the early cosmic 21-cm signal in the radio-quiet environment of lunar orbit (\citealt{Chen2021,Chen2023,Shi2022,Li:2025wye}). 
The mission concept employs a formation of one mother satellite and nine daughter satellites to conduct multi-purpose observations. Among these, one daughter satellite (the so called high frequency satellite) carries a high-precision system dedicated to 21-cm global spectrum measurements in the 30–120 MHz band, targeting the periods of Cosmic Dawn (CD) and the Epoch of Reionization (EoR). The remaining 8 daughter satellites (the so called low frequency satellites) carry out imaging and global spectrum measurements in the 0.1-30 MHz band. The mother satellite communicates with the daughter satellites, to determine their positions, collect their observational data, make on-board processing of the data, and transmit the data back to Earth. 

For most global spectrum measurement systems, impedance matching between the antenna and receiver is essential for maximizing power transfer. However, achieving broadband matching is very difficult due to the physics of the antenna, thus limiting the bandwidth of the system. One possibility to overcome difficulty is to employ a high-impedance design, where a high-input-impedance operational amplifier is used as the first stage of amplification. 
In this case, for all of the observing frequency range, the input impedance of the receiver is much larger than the impedance of the antenna, thus providing a nearly uniform response. Due to the extreme impedance mismatch, most of the power is reflected back to the antenna, but signal acquisition is achieved through voltage transfer rather than power transfer. This architecture overcomes bandwidth limitations and is expected to enable access to a broader frequency spectrum. In addition, since the gain of the operational amplifier depends solely on the ratio of the two feedback resistors, a flat gain response can be achieved.

This approach can be used in ground-based experiment as well as space-borne experiments. Currently, we have employed this design in one of the ground-based receivers at the Hongliuxia station, and also plan to employ it in the high frequency(30-120 MHz) daughter satellite of the Hongmeng project, where the antenna will be switched to several receivers of different designs. The use of multiple receiver designs allows cross-checking, and helps to eliminate systematic errors. In addition, the receiver design of the low frequency satellites also use the high impedance design. In the present paper, we shall mainly discuss the high frequency satellite detector, because at lower frequencies the foreground is much stronger and the detection of 21cm signal is much more challenging.

This paper investigates the characteristics of systematic errors in the high-impedance receiver. Building on the internal calibration scheme designed for this receiver, we analyze the influence of individual error component on the received signal. 
By modeling and combining the contributions of different noise components, we estimate the overall magnitude of the systematic error in this receiver.

The remainder of the paper is organized as follows: Section \ref{sect:cal} describes the high-impedance receiver and the multi-resistor calibration technique; Section \ref{sect:error} discusses the sources of systematic errors; Section \ref{sect:discussion} presents the error analysis and results; and Section \ref{sect:conclusion} concludes with a summary of the work.

\section{HIGH-IMPEDANCE RECEIVER MEASUREMENTS}
\label{sect:cal}

\begin{figure}
\centering
\includegraphics[width=1\textwidth]{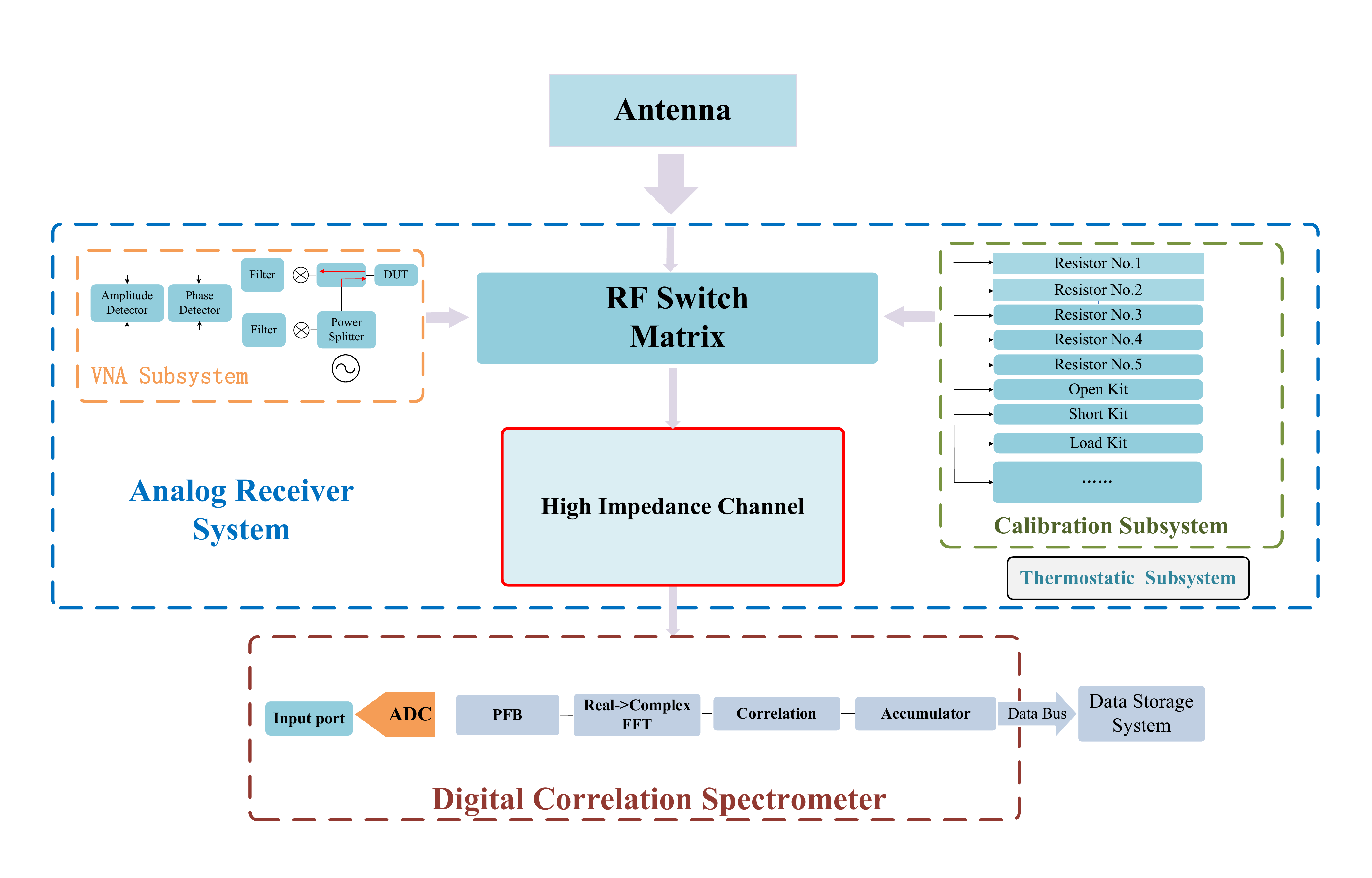}
\caption{\label{fig:schematic}The schematic of the high-impedance receiver.}
\end{figure}

As a special design for 21-cm global spectrum experiments, the schematic of high-impedance receiver is illustrated in the Figure~\ref{fig:schematic}.
The signal from the sky is collected by the antenna, passes through the RF switch matrix to the high-impedance channel, where it is amplified. The high-impedance channel employs the Texas Instruments OPA855 as its first-stage amplifier. The signal then passes through subsequent amplification and filtering stages before being transmitted to the digital correlation spectrometer for sampling and data acquisition. 

Since we employed specially designed omnidirectional antennas in the global spectrum experiments, which are well-suited for sky-averaged observations but inherently provide very low angular resolution, identifying a suitable sky source for calibration is challenging. Conventional calibration techniques that rely on well-characterized astronomical sources cannot be effectively applied. Therefore,  internal calibration mechanisms are used to ensure accurate sky spectrum measurements.The RF switch matrix can be switched to the various calibrators, to allow the receiver gain be calibrated. The receiver also has an vector network analyzer (VNA), which can measure the Scattering parameters (S-parameters) of the antenna and receiver.

In our experiment, the high-impedance receiver operates in the radio-frequency band above 30 MHz, where extreme impedance mismatches between the antenna and channel lead to significant signal distortion. It is therefore essential to construct a model that accurately describes signal propagation within the system. In the EDGES experiment, the noise wave theory was employed as the signal model, enabling correction of the received power to recover the sky temperature~(\citealt{Meys1978,Rogers2012,Monsalve2017}). In the high-impedance receiver, the operational amplifier input presents an extremely high impedance, ensuring that negligible current flows into it. Under such conditions, the accuracy of the noise wave theory is affected, requiring the signal model to be analyzed from a voltage perspective.  

The classical operational amplifier model represents the device as an ideal noiseless amplifier with an equivalent external voltage source and current source, but it neglects mismatch effects that become significant at radio frequencies above 30MHz.
To address this, we extend the framework by introducing the two-port network formalism commonly employed in microwave and RF engineering, thereby establishing a direct relationship between antenna temperature and the received signal. 
This yields a complete signal model for the high-impedance receiver under extreme mismatch conditions, explicitly accounting for multiple reflections, propagation losses, and gain variations~(\citealt{zhang2025precision}).

Based on this model, the total system output can be expressed as:
\begin{equation}
E^{2}=g\left[4R_{a}kT|S_{0}|^{2}+|V_{amb}|^{2}|S_{0}|^{2}+I_{\text{noise}}^{2}|Z_{p}|^{2}+V_{\text{noise}}^{2}+(C_{1}R_{p}+C_{2}X_{p})\right],
\label{eq:total signal}
\end{equation}
where $g$ denotes the system gain. The first term on the right hand side (r.h.s) represents the sky signal received by the antenna, in which the sky temperature is characterized by $T$, and $R_a$ is the antenna resistance value. $S_0$ is defined as the propagation factor, which describes the multiple reflections and transmission losses between the antenna and the channel:  
\begin{equation}
S_{0}=\frac{1 - \Gamma_{a}}{2}\frac{S_{21}(1+\Gamma_{r})}{(1 - S_{22}\Gamma_{r})(1-\Gamma_{a}\Gamma_{\text{in}})}.
\label{eq:propagation factor}
\end{equation}
Here, $\Gamma_a$ denotes the antenna reflection coefficient, while $S_{21}$ and $S_{22}$ represent the S-parameters of the RF cable between the antenna and the channel. 
The term $\Gamma_{in}$ corresponds to the reflection coefficient when looking toward the channel from antenna port, and $\Gamma_r$ denotes the reflection coefficient of the channel. 
The measurement of all reflection coefficients required is carried out by a customized single-port VNA integrated into the system. 
This VNA performs open-short-load (OSL) calibration using three calibration kits placed on the RF switch.
Through OSL calibration, the VNA measures the actual reflection coefficients of the antenna, each resistor source, and the channel.

In the second term in the signal model Equation~\ref{eq:total signal}, $V_{amb}$ represents the cable noise introduced by the RF cable, 
\begin{equation}
|V_{amb}|^{2}=4Z_{0}kT_{amb}\frac{(1 - |\Gamma_{a}|^{2})}{|1 - \Gamma_{a}|^{2}}(\frac{1 - G_{21}}{G_{21}}),
\end{equation}
where $Z_0$ is the characteristic impedance, and $T_amb$ is the ambient temperature the RF cable within. $G_{21}$ denotes the available power gain from the antenna output to the channel input, 
\begin{equation}
G_{21}=\frac{|S_{21}|^{2}(1 - |\Gamma_{a}|^{2})}{|1 - S_{11}\Gamma_{a}|^{2}(1 - |\Gamma_{out}|^{2})}.
\end{equation}
where $\Gamma_{out}$ is the reflection coefficient when looking toward the antenna from channel input,
\begin{equation}
\Gamma_{out} = S_{22} + \frac{S_{12} S_{21} \Gamma_a}{1 - S_{11} \Gamma_a}.
\end{equation} 
The final three terms of Equation~\ref{eq:total signal} describe the noise contributions of the overall system, which are dominated by the first-stage operational amplifier. The third term corresponds to the current noise of the operational amplifier, where $I_{noise}$ denotes the equivalent noise current. 
In the equation, $Z_p$ represents the parallel combination of the output impedance $Z_{out}$ and the channel input impedance $Z_r$,
\begin{equation}
Z_p = \frac{Z_{out} Z_r}{Z_{out} + Z_r}.
\end{equation}
Where $Z_{out}$ is calculated by 
\begin{equation}
Z_{out} = \frac{1+\Gamma_{out} }{1-\Gamma_{out} } Z_0.
\end{equation}

The fourth term $V_{noise}$ represents the equivalent noise voltage of the operational amplifier. The fifth term, expressed as $C_1 R_p + C_2 X_p$, accounts for the correlated contribution of voltage and current noise. Here, $C_1$ and $C_2$ are the real and imaginary parts of the correlation coefficient, while $R_p$ and $X_p$ denote the real and imaginary components of the impedance $Z_p$, respectively.

This model establishes a complete relationship between the antenna temperature and the receiver output power, thereby enabling accurate retrieval of the antenna temperature spectrum.
However, Equation~\ref{eq:total signal} contains five unknown system parameters $g$, $I_{noise}$, $V_{noise}$, $C_1$, and $C_2$, which vary with time.
These parameters define the gain and intrinsic noise characteristics of the high-impedance receiver and require real-time calibration.
To achieve this, a matrix of RF switches is placed in front of the operational amplifier. By switching among five known resistors and constructing a set of equations by Equation~\ref{eq:total signal}, the system parameters can be derived in real time. 
To ensure the effectiveness of this calibration method, the amplification chain is placed in a thermostatic box, which maintains stable system gain within each calibration cycle.

When the source is switched to the resistor, its equivalent antenna temperature corresponds to the physical temperature of the resistor. 
In addition, for the temperature data required by the model, the data acquisition board (DAQ) records the temperatures of each source as well as those of key internal components of the receiver.
With the VNA measurements and temperature data available, the five system parameters can be calibrated.  
Finally, by applying these calibrated parameters to the high-impedance receiver model, the antenna temperature can be determined from the antenna signal.

\section{ERROR SOURCES AND ANALYZE METHOD}
\label{sect:error}

In the high-impedance receiver, the accuracy of the spectrum measurement depends on the precision of the input parameters used in the calibration method. 
The dominant error affecting the final spectrum measurement and calibration are VNA measurement errors, temperature measurement errors, and gain stability errors.

\textbf{VNA measurement errors:} We obtained the reflection coefficients of the antenna, each calibration resistor, and the high-impedance channel directly from the internal vector network analyser (VNA). 
Furthermore, the resistance and impedance values used in the calibration are also derived from these measured reflection coefficients, any uncertainty in the VNA measurements propagates directly through the calibration, ultimately imposing a fundamental limit on spectral accuracy. 
The parallel impedance $Z_p$ used in the model is computed from measurements of the source (antenna or resistor) reflection coefficient and the channel reflection coefficient.
Therefore, its uncertainty is fully determined by the VNA measurement uncertainties of these reflection coefficients and does not need to be treated as an independent uncertainty term in the error budget.

\textbf{Temperature measurement errors:} The receiver employs multiple probes with 0.05 K precision for continuous temperature monitoring. 
During calibration, it is essential to measure the physical temperatures of the resistor sources to estimate the thermal noise they generate.
Additionally, the temperature of the RF cable in front of the high-impedance receiver must be measured to account for noise introduced by cable losses.
Errors in temperature measurement lead to inaccurate estimates of thermal noise, which propagate into the final antenna spectrum. 

\textbf{Gain stability errors:} The calibration method of the high-impedance channel requires gain stability within each switch cycle. To ensure this, we implemented a thermostatic control subsystem that maintains the channel electronics at a constant temperature. Nonetheless, residual gain variations induced by minor temperature fluctuations remain and must be accounted for in the overall error budget.

\begin{figure}
\centering
\includegraphics[width=1\textwidth]{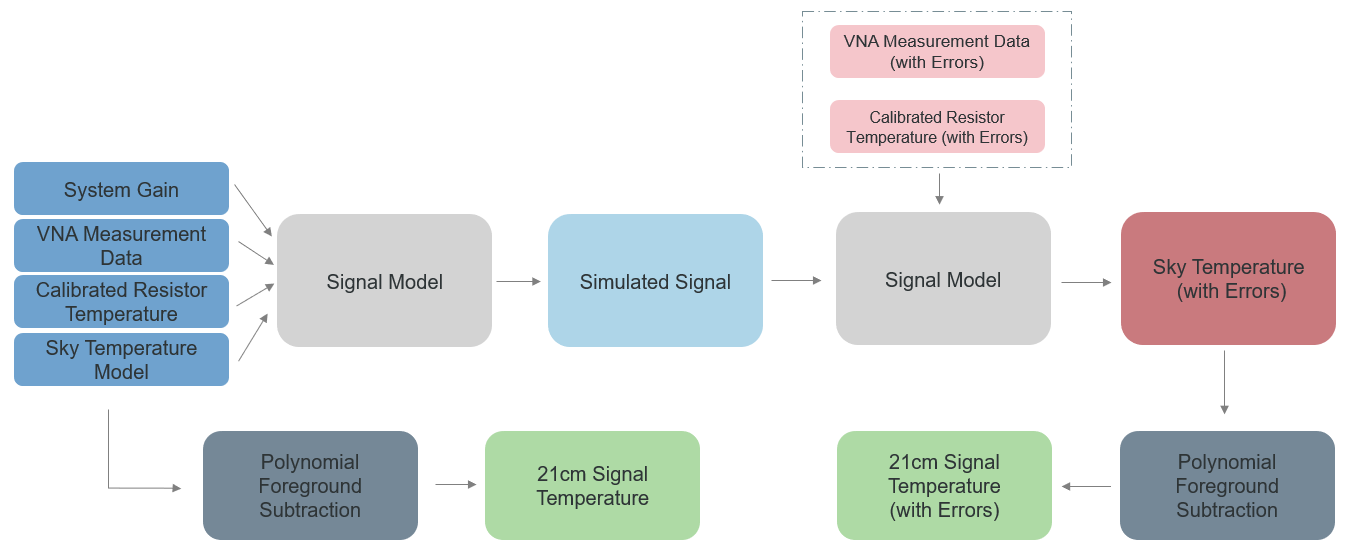}
\caption{\label{fig:steps}Schematic of error propagation analysis.}
\end{figure}

Each systematic error source has a distinct impact on the spectrum. The analytical schematic used to assess these effects is shown in Figure~\ref{fig:steps}.

To quantify the impact of VNA and temperature measurement errors, we first generate error-free simulated observations by inputting the reference (error-free) system gain, VNA reflection coefficients, physical temperatures, and the sky temperature model into the signal model.
Calibration is then performed using the error-affected VNA and temperature data, which are obtained by adding errors to the reference values, resulting in an error-affected sky spectrum.
By comparing the error-affected spectrum with the error-free sky model, the impact of these systematic errors on the sky temperature can be quantified.
We then apply foreground subtraction to both the error-free and error-affected sky spectra using a low-order polynomial fit. 
Direct comparison of the residuals between the error-affected and error-free cases then allows us to quantify the impact of systematic errors on the recovered 21-cm signal spectrum.

For analysis of the error due to gain stability, we introduce gain fluctuations into the model during the generation of simulated observations. These gain error-affected signal are then calibrated using the error-free VNA reflection coefficients and temperature measurements. 
The resulting discrepancy between the error-free and error-affected cases quantifies the impact of gain instability.

\begin{table}[htbp]
    \centering
    \renewcommand{\arraystretch}{2}
    \caption{All sources and value of errors}
    \begin{tabular}{c c c}
        \hline
        \hline
        Error Type & Error Source & Typical Error Value \\
        \hline
        \multirow{6}{*}[0.5ex]{VNA Measurement Error} & Antenna $S_{11}$ Amplitude  & $\pm$0.02dB \\
        & Antenna $S_{11}$ Phase  & $\pm$0.5$^\circ$ \\
        & Channel $S_{11}$ Amplitude  & $\pm$0.02dB \\
        & Channel $S_{11}$ Phase  & $\pm$0.05$^\circ$ \\
        & Calibration Source $S_{11}$ Amplitude  & $\pm$0.02dB \\
        & Calibration Source $S_{11}$ Phase  & $\pm$0.5$^\circ$ \\
        \hline
        \multirow{2}{*}[0.5ex]{Temperature Measurement Error} & Resistance Source Temperature & $\pm$ 0.05K \\
        & RF Cable Temperature & $\pm$ 0.05K\\
        \hline
        Gain Stability Error & Gain Variation & $\pm$ 0.005dB \\
        \hline
    \end{tabular}
    \label{tab:error}
\end{table}

Typical values adopted for each error are summarised in Table~\ref{tab:error}. For the VNA measurement, we assume a typical magnitude uncertainties of 0.02 dB for the antenna and all calibration resistors, and a phase uncertainties of 0.5°. Additionally, the VNA measures the composite input reflection coefficient of the entire  high-impedance channel. Because the input impedance of the first-stage operational amplifier is extremely high, it yields a strong reflected signal and thus a high signal-to-noise ratio (SNR). This substantially improves reflection coefficient measurement accuracy, allowing us to adopt a phase uncertainty of 0.05° and a magnitude uncertainty of 0.02 dB for the channel.

Temperature uncertainties for the resistor noise sources and RF cable are each set to 0.05 K. The gain stability is assigned an uncertainty of 0.005 dB, consistent with the satellite payload design specifications.

In 21-cm global spectrum observation, the foreground emission comprises three dominant components: diffuse Galactic synchrotron radiation, extragalactic radio sources, and Galactic free–free emission. 
Among these, the diffuse galactic emission is the most significant, originating predominantly from synchrotron radiation emitted by relativistic cosmic-ray electrons spiraling in the Galactic magnetic field~(\citealt{De2008}). 
Its spectrum closely follows a smooth power law in frequency and is therefore well approximated, over the frequency range of interest, by a polynomial~(\citealt{Rogers2015}):

\begin{equation}
T_{F}(\nu)=\sum_{i = 0}^{N - 1}a_{i}(\frac{\nu}{\nu_{c}})^{-2.5 + i} 
\end{equation}
where $T_{F}(\nu)$ denotes the brightness temperature of the foreground radiation, $\nu$ is the frequency, $\nu_{c}$ is the center frequency of the observed band, and $a_{i}$ are the polynomial coefficients.  

The redshifted 21-cm signal from the early Universe also exhibits intrinsic frequency dependence. Within the standard cosmological framework, the global 21-cm absorption signature arising during the Cosmic Dawn is predicted to reach a depth of several hundred millikelvin. For our simulations, we adopt the phenomenological 21-cm signal model derived from the EDGES detection~(\citealt{bowman2018absorption}), which features a flattened-Gaussian absorption profile centred at 78 MHz with an amplitude of approximately 500 mK~(\citealt{Sun2024})  
\begin{equation}
T_{21}(\nu)=-A\left(\frac{1 - e^{-\tau^{B}}}{1 - e^{-\tau}}\right),
\end{equation}
where $A$ is the absorption amplitude, and $B$ can be written as
\begin{equation}
B=\frac{4(\nu-\nu_{0})^{2}}{w^{2}}\log\left[-\frac{1}{\tau}\log\left(\frac{1 + e^{-\tau}}{2}\right)\right].
\end{equation}
Here, $\nu_{0}$ denotes the central frequency of the absorption signal, $w$ represents the spectral width of the absorption profile, and $\tau$ characterizes the peak flatness of the absorption feature.

\begin{figure}
\centering
\includegraphics[width=0.8\textwidth]{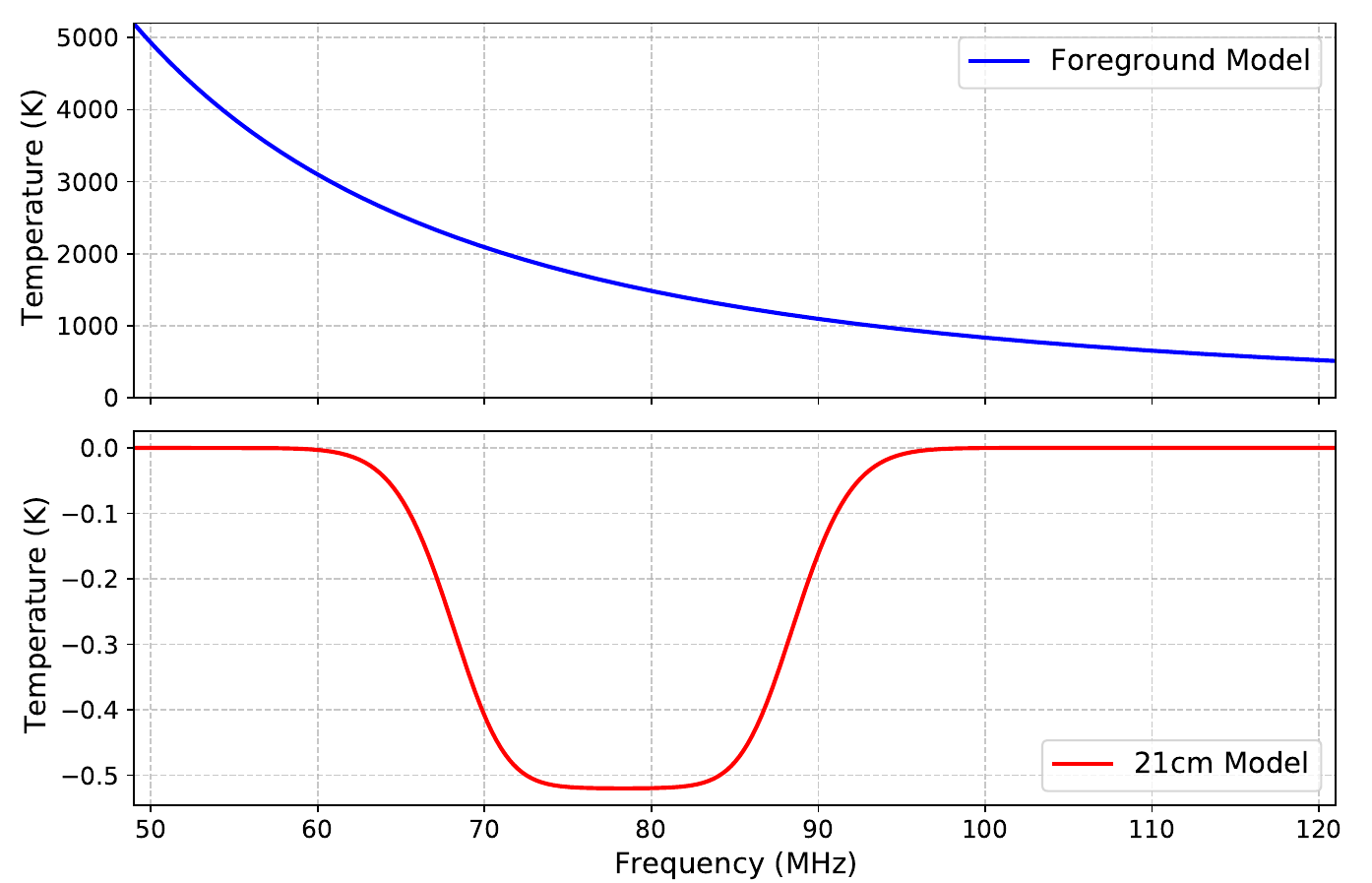}
\caption{\label{fig:skymodel} The sky model used in the simulation is shown in this figure, with the top panel displaying the foreground model from the galaxy and the bottom panel showing the 21-cm absorption feature observed by the EDGES experiment.}
\end{figure}

\begin{figure}
\centering
\includegraphics[width=0.8\textwidth]{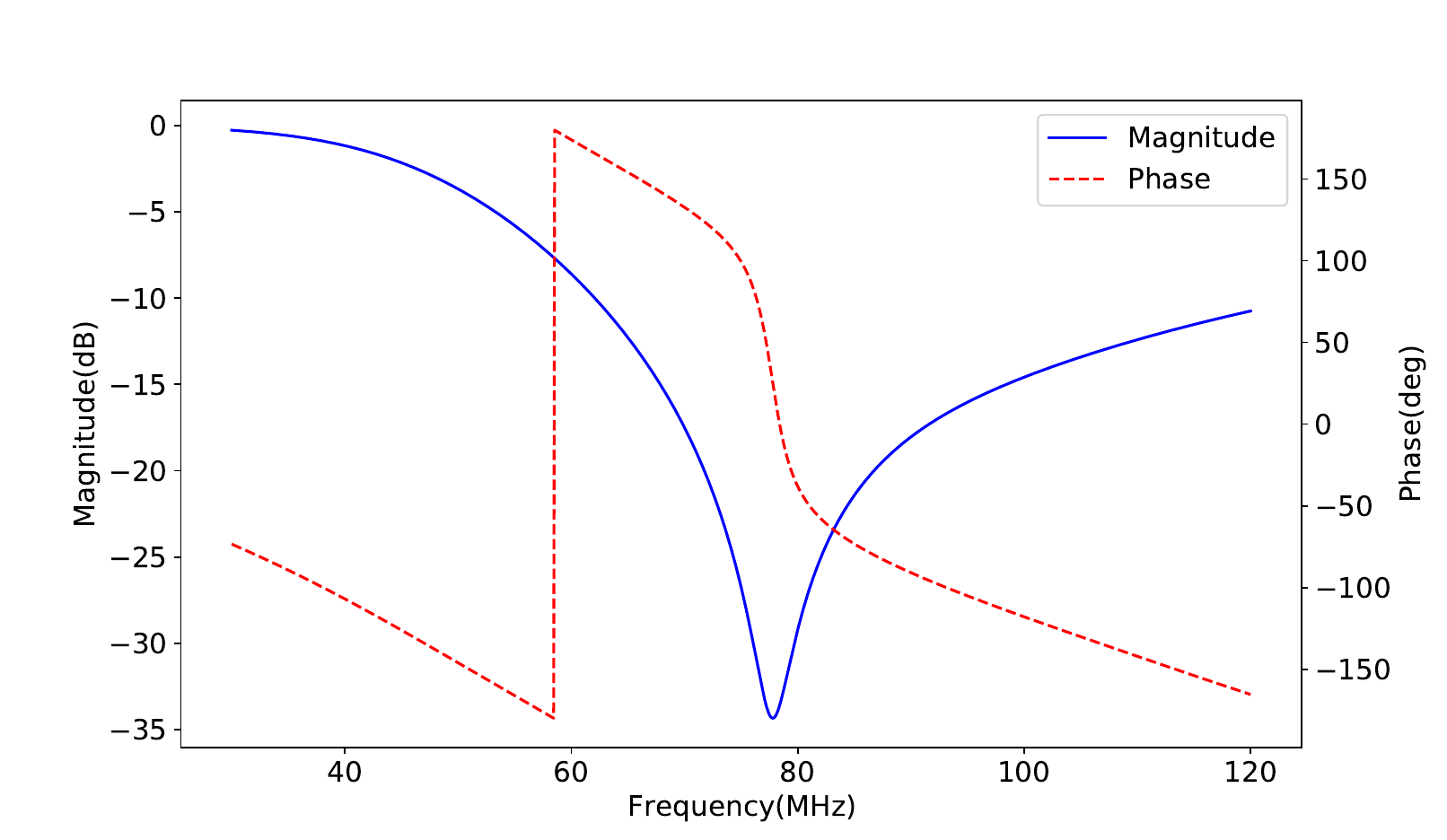}
\caption{\label{fig:antennas11} The S11 parameter of the antenna used in the analysis, with the left vertical axis representing the S11 magnitude in dB, and the right vertical axis indicating its phase in degrees. The resonance of the satellite antenna is optimized near 80 MHz, which corresponds to the central frequency of the absorption feature observed in the EDGES experiment.}
\end{figure}

Figure~\ref{fig:skymodel} shows the simulated foreground spectrum and the redshifted 21-cm absorption signal, the superposition of which constitutes the sky signal model adopted for our analysis. As illustrated, the foreground emission is 4–5 orders of magnitude brighter than the 21-cm signal across the frequency band of interest. 
However, the foreground emission exhibits a relatively smooth variation with frequency, in sharp contrast to the localized absorption feature of the 21-cm signal. 
This difference facilitates effective foreground subtraction. We use a conventional seventh-order polynomial to subtract the foreground component from the 21-cm signal in the sky spectrum.

When constructing the mock data for each source, we fix the system gain at 52~dB, corresponding to the nominal value of the channel gain. The temperatures of the resistor sources and the RF cable are set to the room-temperature of 300~K. For the VNA S-parameter values, the S11 of the antenna is from an electromagnetic simulation. As a fiducial case for analysis, we consider the antenna of the Hongmeng high-frequency daughter satellite preliminary design. The main body of the satellite comprises a monopole antenna with a bottom body, which forms part of the whole antenna and houses the satellite instruments. Figure~\ref{fig:antennas11} shows the simulated S-parameter of this monopole antenna within the 50--100~MHz band. This antenna has a resonant frequency around 80 MHz, where the reflection coefficient of antenna is better than -25~dB. For the S11 values of the calibration sources and receiver, we use the measured values in the laboratory from a set of instrument we built.

The insertion loss of the RF switch matrix and its frequency-dependent characteristics were characterized in the laboratory using a high-performance external two-port VNA through multiple rounds of precise measurements, with the measured insertion loss exhibiting a smooth and monotonic dependence on frequency. Since very tiny insertion loss variations exist among different ports of the RF switch matrix, the S-parameters corresponding to each signal path were measured individually and characterized with high precision in the laboratory. During calibration, different switch paths are modeled and treated separately, thereby mitigating the impact of port-to-port inconsistencies. The measured loss differences among different ports in the present system are approximately 0.0002 dB and can be accurately quantified. Furthermore, for each switch port, the insertion loss shows only very tiny variations under repeated measurements. The measurements show that the switch insertion loss exhibits a standard deviation of approximately 0.0007 dB over 2000 measurements, showing only overall amplitude variations and not introducing additional spectral features. This deviation is regarded as part of the gain variation error in the Table~\ref{tab:error}.

In addition to analyzing the individual error sources, we apply the Monte Carlo method to assess the combined effects of all errors, providing a more accurate approximation of realistic observational conditions. 
In the Monte Carlo analysis, all errors are modelled as following the Gaussian distributions, with standard deviations set to the magnitudes adopted in the individual error assessments. We generate 10,000  combinations by randomly sampling these distributions. 
For each combination, simulated data are constructed and calibrated to recover the sky spectrum. After foreground subtraction from the sky spectrum, the deviation caused by the combined errors is obtained by subtracting the error-free residual signal from the error-contaminated one. By analyzing the results of 10,000 combinations, the impact of the errors on the high-impedance receiver can be assessed statistically.

\section{RESULTS AND DISCUSSION}
\label{sect:discussion}

\begin{figure}
\centering
\includegraphics[width=0.8\textwidth]{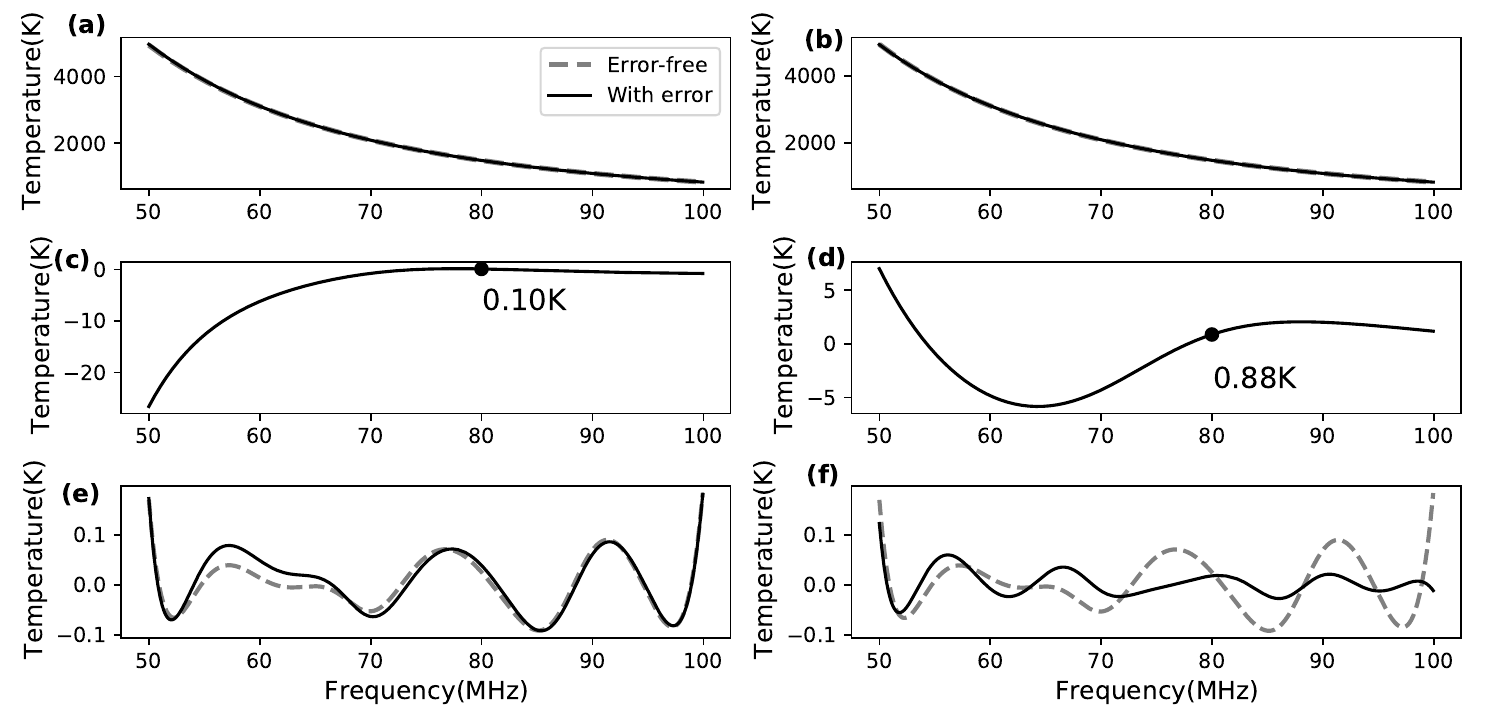}
\caption{\label{fig:antennavnaerror} The impacts of the antenna S11 measurement error in magnitude (left column) and phase (right column). Top row (panels a,b): variations in the calibrated sky temperature; middle row (panels c,d): the differences between the model temperature and the calibrated temperature; bottom row(panels e,f): the residue after polynomial foreground subtraction.
}
\end{figure}

We first evaluate the impact of each individual error source on the final 21-cm signal, with the error magnitudes set to the typical values listed in Table~\ref{tab:error}, e.g. 0.02 dB in magnitude or $0.5^\circ$ in phase.
Figure~\ref{fig:antennavnaerror} shows the impacts of the antenna S11 measurement errors due to the VNA.
In the figure, the dashed line represents the error-free case, while the solid line denotes the error-affected case.
The left and right columns of the figure show the errors due to the magnitude and phase of the antenna S11 respectively. The first row, i.e. Panels~(a) and~(b), show the variations in the calibrated sky temperature.  The second row, i.e. Panels~(c) and~(d), displays the differences between the model temperature and the calibrated temperature, where the error impacts on the sky temperature can be clearly observed, and the markers indicate residuals at 80 MHz, the central frequency of the EDGES absorption profile.
The third row, i.e. Panels (e) and (f), shows the residue after polynomial-based foreground subtraction.  
It can be seen that at 80 MHz, the impacts of VNA magnitude and phase errors on the sky temperature are below 1~K, while their effects to the 21-cm signal are on the order of 10~mK.

\begin{figure}
\centering
\includegraphics[width=0.8\textwidth]{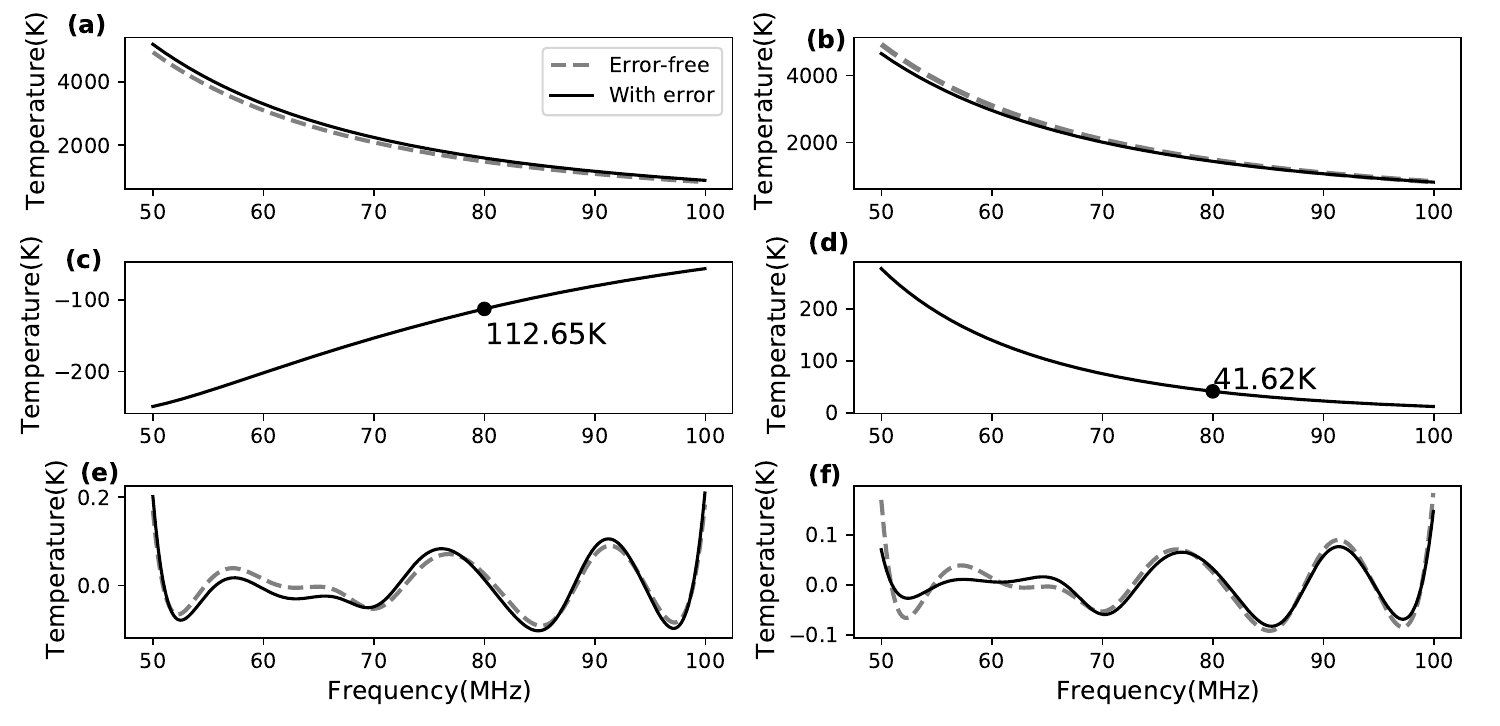}
\caption{\label{fig:channelvnaerror} The impacts of the high-impedance receiver S11 error, the panel arrangement is similar to that of  Figure~\ref{fig:antennavnaerror}.}
\end{figure}

In an arrangement similar to Figure ~\ref{fig:antennavnaerror}, Figure~\ref{fig:channelvnaerror} shows the impacts of the error in the S11 of the high-impedance receiver due to the VNA. The first row displays the error-free sky model (dashed line) alongside the spectrum affected by the measurement error, the second row shows the resulting error in the sky temperature, which can be more than 100~K at 80~MHz for the magnitude error shown in panel (c). However, this is mostly a smooth variation, so in the third row, the residues are not so large after the  
polynomial-based foreground subtraction, only on the order of $\sim$10~mK as can be seen in panel (e).

\begin{figure}
\centering
\includegraphics[width=0.8\textwidth]{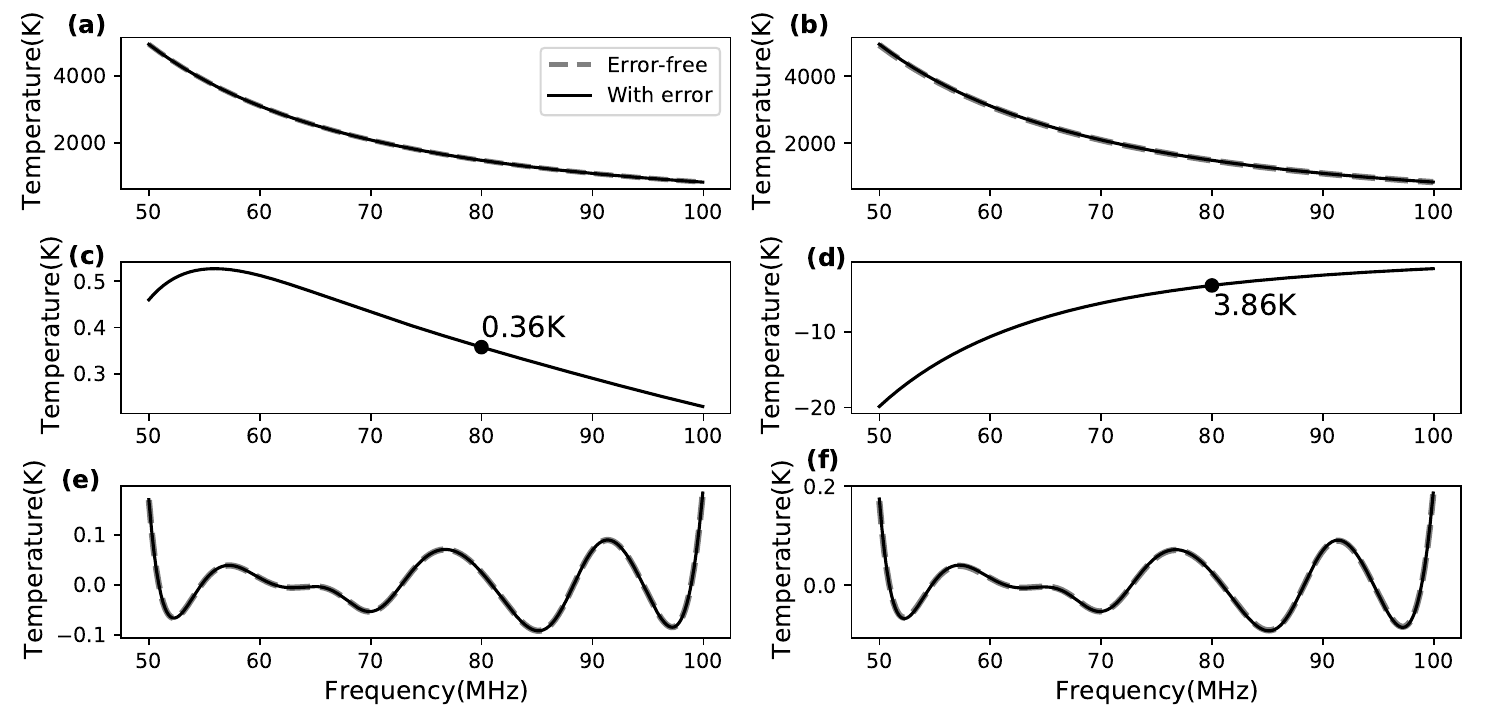}
\caption{\label{fig:resistancevnaerror} Impact of calibration source reflection coefficient measurement error. The panel arrangement is similar to that of  Figure~\ref{fig:antennavnaerror}.}
\end{figure}

In Figure~\ref{fig:resistancevnaerror}, we illustrate the effects of VNA measurement errors in the calibration resistors.
Panels in the left column show the impact of resistor S11 magnitude errors. As seen in Panels~(c) and (e), at 80~MHz these magnitude errors induce deviations of approximately 0.36~K in the sky temperature and 0.07~mK in the foreground-subtracted residual signal, respectively.
Panels in the right column present the impact of resistor S11 phase measurement errors. The effects of phase errors are relatively minor, with the deviation in the foreground-subtracted residual signal being only about 0.13~mK at 80~MHz.

\begin{figure}
\centering
\includegraphics[width=0.8\textwidth]{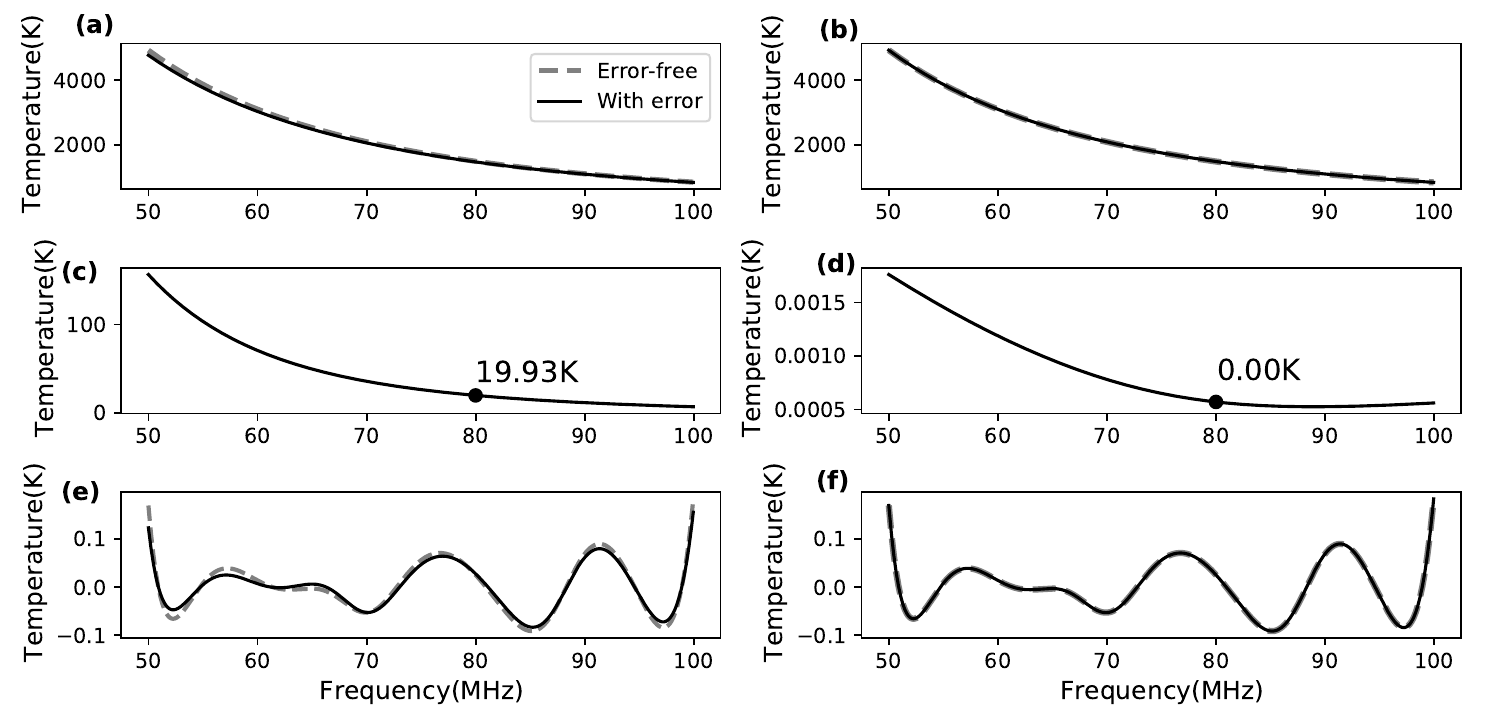}
\caption{\label{fig:temerror} The impact of physical temperature measurement error of the resistor source (left column) and RF cable (right column). The top row (panels a,b): calibrated sky temperature; the middle row (panels c,d): different between model and calibrated temperature; the bottom row (panels e,f): the residues after polynomial foreground subtraction. 
}    
\end{figure}

In the high-impedance receiver, the physical temperature of the resistor sources needs to be measured during calibration. Errors in these temperature measurements lead to inaccuracies in the calibrated system parameters, thereby introducing deviations into the final spectral measurements. Furthermore, the RF cable may generate noise due to losses, and an inaccurate measurement of the RF cable temperature may also produce error. 
Figure~\ref{fig:temerror} illustrates the impacts of physical temperature measurement inaccuracies in the resistor source (left column) and RF cable (right column) on the observations. 
Panels~(a) and (b) show the calibrated sky temperature with and without these errors, 
(c) and (d) show the difference between the model and calibrated sky temperature, the impact decreases with increasing frequency, with a deviation of $\sim$20~K for source resistor and $\sim$0 K for RF cable at 80~MHz. The error due to the RF cable temperature measurement errors is significantly smaller compared to other error sources, because the RF cable is only about 10~cm in length and has little loss, making the noise contribution from the cable a small fraction of the total signal.
Panels~(e) display the influence of the source resistor temperature error on the residual signal after polynomial foreground subtraction, indicating that the impact remains below 20~mK across most of the 50--100~MHz band, and (f) shows again that the RF contribution can be neglected.

\begin{figure}
\centering
\includegraphics[width=0.4\textwidth]{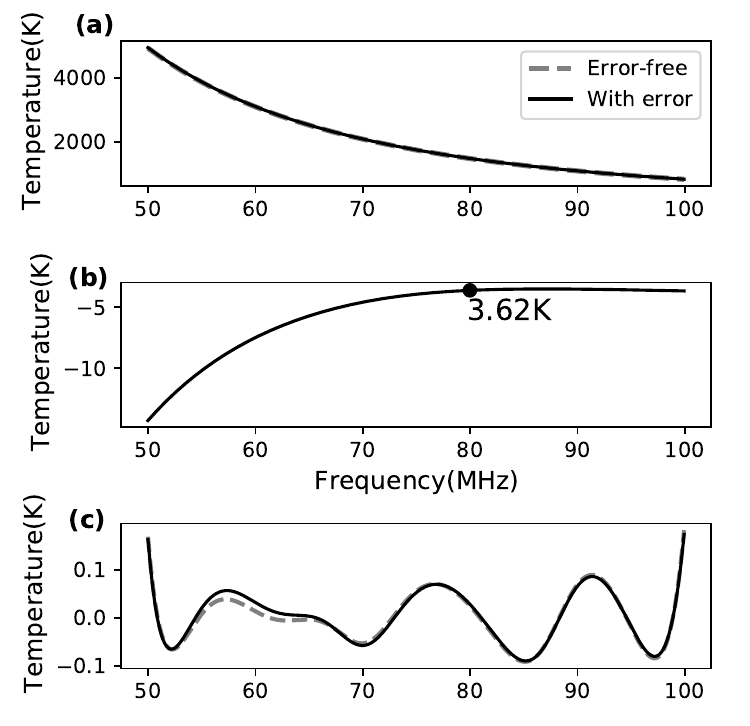}
\caption{\label{fig:gainerror} Impact of gain stability error for the typical value given in Table\ref{tab:error}. Panel (a) shows the sky temperature, panel (b) shows the difference between model and calibrated spectrum, and panel (c) show the residues after foreground subtraction. }
\end{figure}

The high-impedance receiver perform periodic calibration measurements by toggling a RF switch, sequentially acquiring signals from the antenna and different calibration resistor sources . This procedure requires the system gain to remain constant within a calibration cycle. 
However, gain variations induced by temperature fluctuations, as well as inconsistencies among the ports of the RF switch, introduce gain stability errors that degrade the spectral accuracy. Assuming a gain variation of a typical value of 0.005 dB as assumed in Table~\ref{tab:error}, an error would be induced. Panels~(a) and (b) of Figure~\ref{fig:gainerror} illustrate the variations in the sky temperature caused by gain instability, showing that the impact decreases with increasing frequency. Panels~(c) show the residual spectrum after polynomial foreground subtraction, revealing that the effect of the gain instability we assumed  is at the level of approximately 10~mK.

\begin{figure}
\centering
\includegraphics[width=1\textwidth]{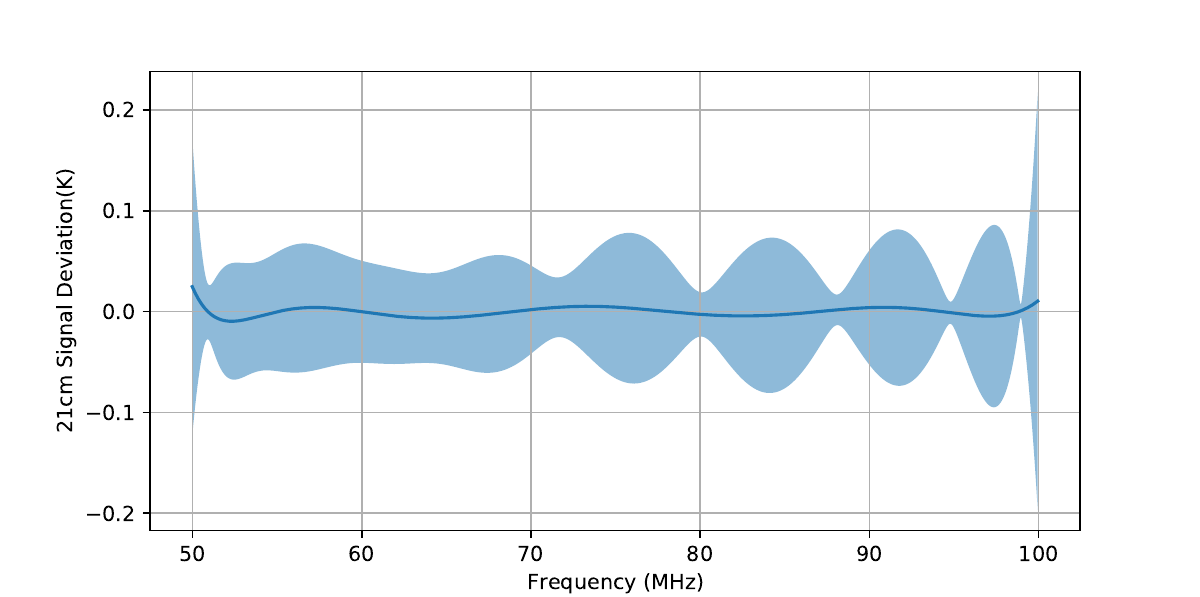}
\caption{\label{fig:mcresult} Impact of 10,000 random error combinations on the 21-cm signal.    }
\end{figure}

It can be seen that each error source exerts a distinct influence on the results.
Among these sources, the errors in the high-impedance channel reflection coefficient have the largest effect on the sky temperature. However, for global spectrum experiments, the primary concern is the variation in the 21-cm spectrum after polynomial-based foreground subtraction. In this respect, antenna phase measurement errors impose the most significant impact on the recovered 21-cm signal.

In addition, the Monte Carlo method provides a more comprehensive assessment by generating 10,000 random combinations of systematic errors. After calibration and foreground subtraction, the corresponding residual signals are derived. By subtracting these from the error-free residual signals, the impacts of these 10,000 combinations of errors on observations are quantified. The results are shown in Figure~\ref{fig:mcresult}, where the solid line represents the frequency-dependent mean of 10,000 times error impacts, and the shaded region denotes the $1\sigma$ dispersion of the residuals. It can be seen that, within the 50–100~MHz band, the impact of errors on most frequency points is below 0.1~K, and less than 30~mK near the center of the absorption trough around 80~MHz.

\begin{figure}
\centering
\includegraphics[width=1\textwidth]{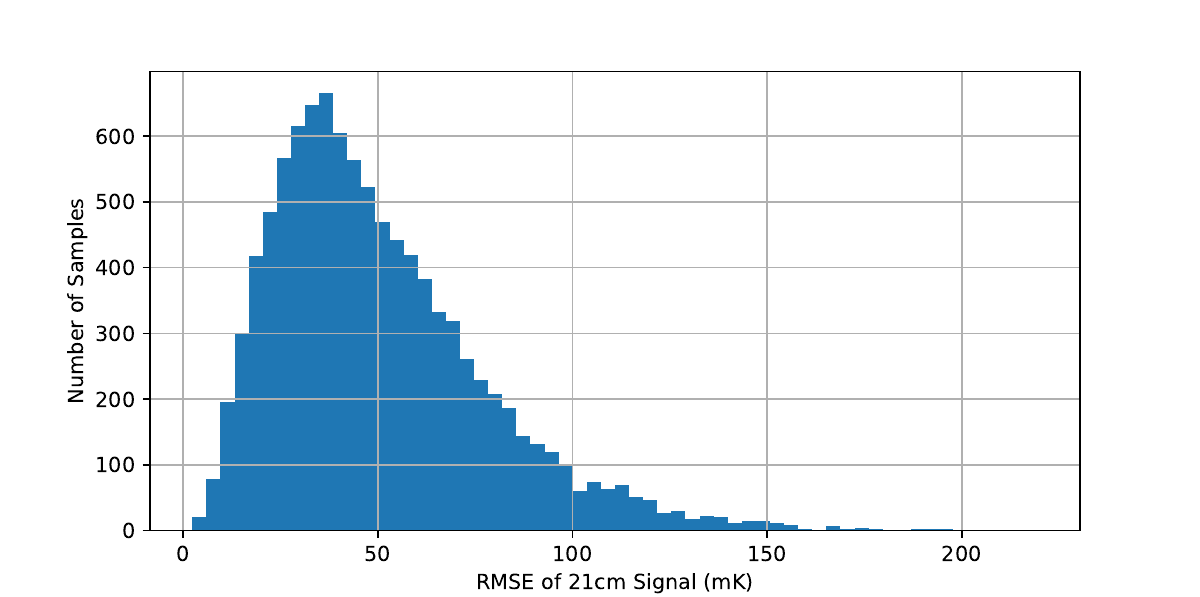}
\caption{\label{fig:mcrmse}  RMSE result of Monte Carlo method.}
\end{figure}

A statistical analysis was performed on the data from these 10,000 sampled instances by calculating the root mean square error (RMSE) of the error impacts within the 50–100~MHz band. 
The results are shown as a histogram in Figure~\ref{fig:mcrmse}, where the horizontal axis represents the RMSE of the error impacts across the band, and the vertical axis indicates the number of samples corresponding to RMSE value. 
Analysis of the sampled data distribution shows good agreement with a Gamma distribution characterized by a shape parameter of $k\approx 3.15 $ and a scale parameter of $\theta \approx 15.45 $. This distribution arises from the nonlinear accumulation of multiple independent Gaussian noise sources within the system.
The distribution exhibits a clear positive skew distribution, with the tail slowly extending toward higher values. Most RMSE values cluster near the peak value, while larger RMSE are relatively rare but elongate the right tail of the distribution.
The histogram peaks at approximately 35~mK, representing the most frequent RMSE magnitude among the simulations. Most simulated errors are significantly smaller than the absorption feature reported by the EDGES experiment.

\section{CONCLUSIONS}
\label{sect:conclusion}
The 21-cm global spectrum experiment provides a crucial approach for probing the early history of the Universe. 
Most such experiments match the antenna impedance to the receiver for maximum power transfer. However, the challenge of broadband antenna design limits the bandwidth. To address this, we developed a high-impedance receiver that uses a high-input-impedance operational amplifier in the first stage.
Unlike conventional matching systems, this high-impedance receiver requires the voltage signal from the antenna, eliminating the need for impedance matching and thereby overcoming broadband limitations. Due to its wide bandwidth, the high-impedance receiver is expected to retrieve cosmological information over an extended redshift range (\citealt{zhang2025precision}).

The high-impedance receiver, currently deployed for global spectrum observations at the Hongliuxia station, is also well-suited for spaceborne experiments.
Ground-based implementations of such experiments are significantly constrained by the Earth's ionosphere, complex ground effects and radio frequency interference by human activities. To address these challenges, the Hongmeng Project  employs a satellite constellation to conduct spectral observations from the lunar orbit (\citealt{Chen2021,Chen2023,Shi2022,Li:2025wye}). In this project, a daughter satellite with an integrated antenna design is equipped with a high impedance receiving channel. By exploiting the natural shielding effect of the far side of the Moon, this strategy effectively mitigates the limitations inherent to terrestrial experiments.

This paper presents a detailed analysis of the primary error sources in the high-impedance receiver. The error sources are divided into three main categories: VNA reflection coefficient measurement errors, temperature measurement errors, and gain stability errors. These are further categorized into nine specific errors based on their distinct sources.
By assigning error values to each source, we simulate their individual effects and examine their influence on both the sky temperature and the residual signals obtained after polynomial-based foreground subtraction. The results demonstrate that each error term introduces distinct impacts, with magnitudes ranging from a few millikelvin to several tens of millikelvin in the 21-cm signal observations.
Furthermore, a Monte Carlo approach is employed to generate random combinations of error sources. Incorporating these combinations, we perform extensive sampling to assess the cumulative impact of errors on the spectrum, followed by statistical analysis. The results show that the influence of systematic errors on the recovered 21-cm signal within the 50–100 MHz band follows a Gamma distribution with a peak around 35~mK. Given that the 21-cm absorption feature reported by EDGES is substantially larger than this level, our findings indicate that the high-impedance receiver possesses strong robustness to systematic uncertainties, thereby enabling effective detection of the 21-cm signal within realistic error ranges.  

\begin{acknowledgements}
We thank Juyong Zhang, Yougang Wang, Yidong Xu, Bin Yue, Shifan Zuo who helped with various aspects on the work. This work is supported by the China's Space Origins Exploration Program  GJ11010201 and GJ11010405, the NSFC grants 12273070, 12361141814, 12473094, 12203061, 12303004, the National Astronomical Observatories of the Chinese Academy of Sciences(No.E5ZQ0901), Chinese Academy of Science Instrument R\&D program grant ZDKYYQ20200008, and by the Specialized Research Fund for State Key Laboratory of Radio Astronomy and Technology.
\end{acknowledgements}




\bibliographystyle{raa}
\bibliography{refs}

\label{lastpage}

\end{document}